\documentclass[letterpaper]{article} 
\usepackage{aaai2027}  
\usepackage[hyphens]{url}  

\newif\ifwithappendix
\withappendixtrue    

\urldef\fullversionurl\url{https://arxiv.org/abs/NNNN.NNNNN}

\newcommand{\AppRef}[1]{Appendix~#1}

\newcommand{\AppRefWithURL}[1]{%
  \AppRef{#1}%
  \ifwithappendix\else
    \footnote{Full version:
      \fullversionurl.}%
  \fi
}

\usepackage{graphicx} 
\usepackage{tikz}
\usetikzlibrary{positioning,arrows.meta}
\usepackage{xcolor}
\usepackage{cuted}
\newif\ifcommentson
\commentsonfalse

\usepackage{natbib}  
\usepackage{caption} 
\usepackage{algorithm}
\usepackage{algorithmic}

\usepackage{newfloat}
\usepackage{listings}
\usepackage{array}

\DeclareCaptionStyle{ruled}{labelfont=normalfont,labelsep=colon,strut=off} 
\floatstyle{ruled}
\newfloat{listing}{tb}{lst}{}
\floatname{listing}{Listing}

\usepackage{booktabs}

\title{Trace Comparison for Actionable Diagnostics and Improvement of Agentic Systems}
\author{
    Sergey Zeltyn, Iftach Shoham, Dany Moshkovich, Ido Levy,
    Inna Skarbovsky, Roy Abitbol, Segev Shlomov\corresponding
}

\affiliations{
    IBM Software Innovation Lab, Haifa, Israel\\
    segev.shlomov1@ibm.com
}
\begin{document}

\maketitle

\begin{abstract}
Teams build agentic systems on a frontier language model, then move to a smaller
and cheaper one for production. Performance drops, and neither benchmark scores
nor raw execution traces tell a developer which part of the system broke. We
present comparison analytics, a capability deployed in IBM AgMentor that
treats a successful run as a demonstration and finds where a failed run of the
same task first departs from it. Comparing the two runs component by component
localizes the earliest behavioral difference rather than the symptoms that
follow from it, and pooling those differences across many runs yields recurring
failure patterns with proposed changes that a developer reviews, applies and
revalidates. Across three agentic systems, trace-guided changes improve task success and run-to-run reliability. In the CUGA backbone-migration experiment, they recover roughly $40\%$ of the AppWorld performance lost when the backbone is swapped; in self-comparison, they substantially improve run-to-run consistency. The
results suggest that the approach is most useful when failures reflect
unreliable behavior rather than a fundamental capability gap.
\end{abstract}

\begin{figure*}[ht]
    \centering
    \includegraphics[width=\linewidth]{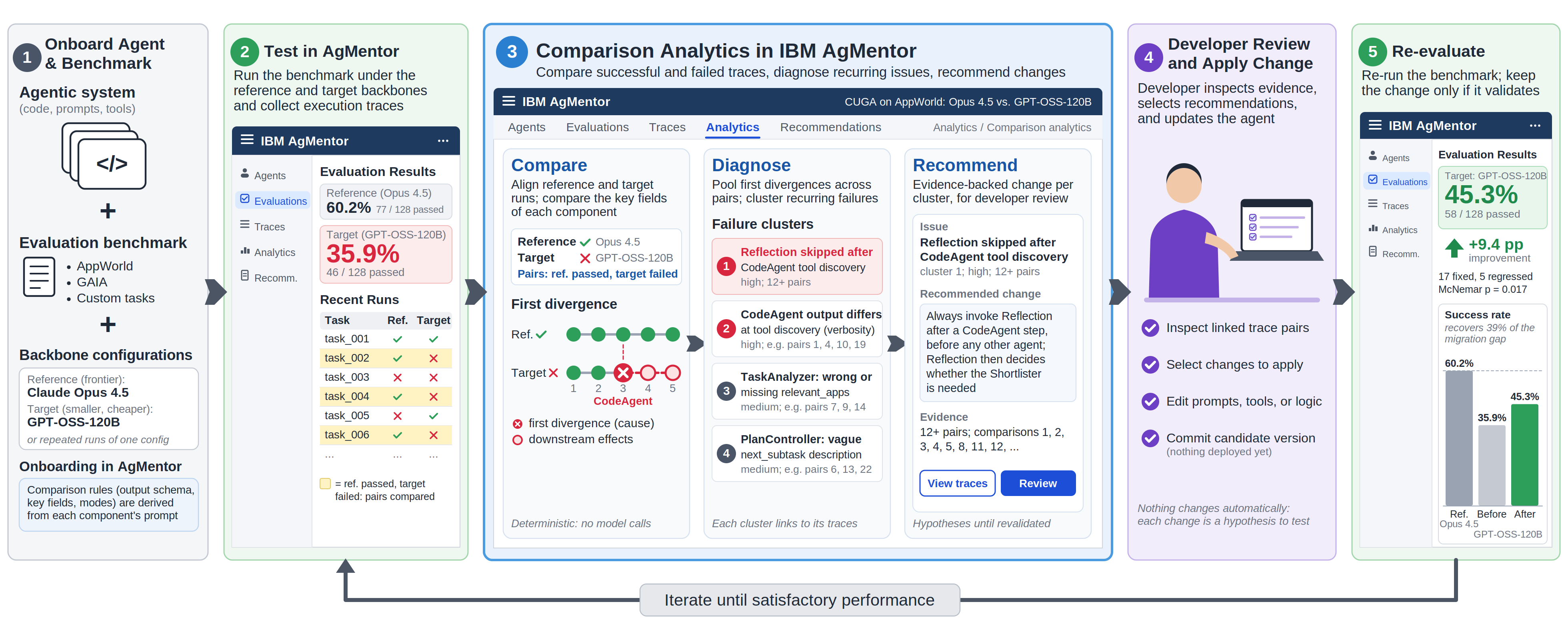}
\caption{Comparison analytics in the IBM AgMentor developer workflow.
After onboarding an agent and its evaluation, developers use comparison
analytics to contrast successful and failed executions, identify recurring
failure patterns, and generate evidence-backed recommendations. Candidate
changes are then reviewed and re-evaluated in a closed validation loop.}   
\label{fig:agmentor-workflow}
\end{figure*}

\section{Introduction}

An agentic system decomposes a task across specialized components, such as
planning, tool selection, code generation, and recovery, each realized by
prompting a language model \cite{wang2024survey}. We call the language model that serves these
components the system's \emph{backbone}. Developers usually build a first
working version on a frontier backbone, which offers the strongest capabilities
and makes it unlikely that early failures are caused by the model itself.
Production changes the calculus. An agentic system issues many model calls per
task, so a frontier backbone is expensive and slow, whereas a smaller or
open-weight backbone cuts cost and latency and can run on constrained, private,
or on-premises infrastructure \cite{belcak2025small,chen2024frugalgpt}. Another approach replaces expensive LLM-based decision components with lightweight classifiers
trained on execution traces~\cite{levy2026tabagent}. Swapping the backbone
rarely preserves behavior. Prompts, output schemas, and control logic were
written against the original model, and a smaller backbone often fails not
because the task is beyond it but because the surrounding system assumes
conventions the new model does not follow \cite{wang2026promptbridge}. The same
difficulty arises with no backbone change at all, because agentic systems are
non-deterministic and a task that succeeds on one run can fail on the next \cite{atil2025nondeterminism}.

In both cases the developer asks the same question: which component broke, and
what should change. A benchmark score answers neither, because it reports only
that a run failed. Prior work on web agents has demonstrated
the importance of component-level evaluation for identifying
performance bottlenecks that end-to-end evaluation
obscures~\cite{shlomov2025grounding}. An execution trace records what happened during a run as a structured log of model calls, tool invocations, and intermediate outputs, but one failed task can span dozens of steps, and the step where the run went wrong is rarely the step where the error surfaced. Inspecting and comparing such traces across backbones, tasks, and repeated runs remains time-consuming, difficult to reproduce systematically, and hard to scale to large evaluations. 


Three lines of work bear on this, and each stops short of the question.
Observability platforms and the OpenTelemetry GenAI conventions
standardize execution traces~\cite{openllmetry2025,langfuse2026},
while benchmarks and LLM judges measure outcomes~
\cite{yehudai-2026-survey,zheng2023judging,zhuge2025agent};
judges are costly on long traces and inconsistent across
benchmarks~\cite{lu2025agentrewardbench}. Failure attribution
identifies responsible components and steps, but accuracy remains
low~\cite{zhang2025whowhen,deshpande2025trail}, while stronger
methods require replaying perturbed steps~\cite{zhang2025agentracer},
which is unavailable for previously collected telemetry.
Automated repair and harness adaptation search over prompts, tools
and orchestration~\cite{chen2026harnessfix,yang2026harness}, but
optimize without explaining changes that enterprise developers
must approve. Our prior work found that judges analyze failures
better with matched successful and failed pairs than with failures
alone~\cite{mulian2026agentfixer}. We build on that insight
without the cost and reproducibility limits of judge-based
pairwise comparison. \AppRefWithURL{B} discusses each line in full.

We present comparison analytics, which turns telemetry that already exists into
component-level diagnoses without re-executing anything. For a given task it
pairs a successful run with a failed one, aligns the two step by step at the
level of individual agent invocations, and compares the aligned outputs field by
field. The comparison rules are specific to each agent and are synthesized once,
offline, by an LLM reading that agent's prompt. From then on the trace-level comparison runs deterministically without model calls; an LLM is used only to interpret the resulting aggregate. Each pair produces a trace comparison report that
highlights its \emph{first divergence}, the earliest invocation whose output
differs behaviorally between the two runs, while also recording subsequent
divergences and their downstream effects. These reports are then aggregated, and
an LLM analyzes the aggregate to cluster recurring failure modes, identify likely
root causes, and propose changes. The developer chooses which changes to apply
and re-runs the benchmark to confirm they help. The same machinery covers two
situations. In \emph{backbone migration} the two runs come from different
backbones. In \emph{self-comparison} both come from repeated runs of one
configuration, and the question is why a task sometimes fails.

The capability is deployed in AgMentor (Agent Mentor), an IBM system for
assessing and improving agentic systems across their lifecycle. Developers
onboard their own systems, evaluation results, execution traces, and model
configurations, and comparison analytics runs as one of the analytics AgMentor
supports.

We evaluate on three agentic systems that differ in orchestration and trace
format: CUGA~\cite{shlomov2025cuga}, a LangGraph ReAct
agent~\cite{yao2023react,langgraph2025}, and MiroFlow~\cite{su2026miroflow}.
On AppWorld~\cite{trivedi2024appworld}, one round of trace-guided changes
recovers roughly $39\%$ of the task success CUGA loses when its Opus~4.5
backbone is replaced by GPT-OSS-120B, a statistically significant gain, and
changes derived for the ReAct agent from the easy tasks also improve the
larger Test-Normal and Test-Challenge sets. On GAIA~\cite{mialon2024gaia},
self-comparison makes the ReAct agent markedly more consistent across
repeated runs. Two findings matter more than the totals. First, gains concentrate on medium-difficulty tasks and are much smaller on hard tasks, a pattern consistent with trace-guided adaptation being less
effective when the remaining gap primarily reflects model capability. Second, recommendations are hypotheses rather than fixes: some plausible ones do not survive re-evaluation, which is why the developer stays in the loop and revalidation is part of the workflow rather than an optional check.

We make three contributions. First, comparison analytics itself, deployed in
AgMentor, which turns traces a team already collects into component-level
divergence records and developer-reviewable changes, while performing trace-level comparison deterministically without LLM calls. Second, evidence across backbone migration and run-to-run instability that the resulting
changes recover a substantial share of what is lost when a frontier backbone
is swapped for a cheap one and transfer to larger task sets. Third, a scope
condition that matters to a practitioner deciding whether to try it: the
approach helps when the smaller backbone is capable but unreliable, not when
the capability is absent, and its recommendations are hypotheses that must be
revalidated. Figure~\ref{fig:agmentor-workflow} places comparison analytics
within AgMentor's end-to-end developer workflow, from evaluation and diagnosis
through validated agent improvement.


\section{Approach}


As shown in Figure~\ref{fig:agmentor-workflow}, comparison analytics is one stage in a broader AgMentor improvement cycle; we now describe how successful and failed executions are compared to produce diagnoses and recommendations.

\paragraph{Hypothesis.}
A successful execution provides a demonstration of one way the task can be
completed. Our working hypothesis is that the behavioral differences between a
successful and a failed execution of the same task reveal requirements that the
failed execution did not satisfy, and that these requirements can be extracted
from existing execution telemetry using comparison rules derived from
the application's prompts and output schemas, without weight updates, execution
replay, or search over alternative system configurations. In backbone
migration, this amounts to transferring behavioral requirements observed under
a stronger reference backbone to a weaker target backbone. In self-comparison,
the same principle is applied to successful and failed executions of the same
configuration. The hypothesis also suggests a scope condition: transfer should be most useful when failures reflect inconsistent execution of behaviors the target backbone
can sometimes perform, and less useful when the remaining gap primarily
reflects model capability. We examine this pattern empirically below.

\paragraph{Setting.}
We take an agentic system to be a set of \emph{components} $c_1,\dots,c_K$
arranged in a workflow, where a component is one prompt together with the output
format that prompt asks for. In CUGA, for example, the components include
TaskAnalyzer, PlanController, CodeAgent, Shortlister, and Reflection. Components
are not autonomous agents; they are addressable units of the workflow and the
granularity at which we localize failures.

The input is a set of execution traces for a benchmark, produced under a
\emph{reference} configuration and a \emph{target} configuration. In
\emph{backbone migration}, the two configurations use different backbones, with
the stronger one serving as the reference. In \emph{self-comparison}, both runs
use the same configuration, and \emph{reference} simply designates a successful
run. The comparison procedure itself is identical in both settings.

The procedure may also use a language model, which we call the \emph{analysis
LLM} to distinguish it from the backbones under study. Analysis-LLM calls are
used to prepare comparison rules and to interpret and aggregate the resulting
comparison reports, but not during the potentially compute-intensive
trace-comparison stage itself. This stage aligns and compares every relevant
step of every trace deterministically, making trace-level comparison
reproducible.

\subsection{AgMentor Overview}


Comparison analytics is deployed as one analytics capability within AgMentor,
an IBM-developed system for assessing and improving agentic applications across
their lifecycle, from development and pre-production testing through production
operation. Enterprise adoption of these systems depends on being able to show
that they behave acceptably on accuracy, consistency, latency, cost, policy
compliance, and robustness at the same
time~\cite{shlomov2026governance,moshkovich2025agentops}. AgMentor brings these
properties into a common improvement loop that runs from discovering a system's
intended behavior, through instrumentation and testing, to issue detection,
diagnosis, recommendation generation and optimization, application of changes,
and revalidation. This extends prescriptive process monitoring~\cite{zeltyn2022prescriptive}
to agentic systems.

Two AgMentor properties matter for this paper. First, comparison analytics is
customized to each agentic application during onboarding. AgMentor's discovery
step inventories the application's prompts and output schemas and assigns stable
identities to its components. A dedicated configuration skill then uses this
information to generate the application-specific comparison rules that
determine how outputs of each component are extracted and compared. This
customization is automated and can be regenerated as the application evolves.

Second, once configured, comparison analytics operates on execution telemetry in
a standardized representation based on the OpenTelemetry GenAI semantic
conventions. This separates the comparison procedure from the underlying
telemetry collection and storage infrastructure and allows the same analytics
implementation to operate across deployment environments, while retaining the
application-specific comparison rules generated during onboarding.

Comparison analytics is one of several analytics AgMentor can combine in an
improvement pipeline. The system can weigh recommendations against those from
other analytics and against objectives such as cost, latency, and implementation
effort, validate proposed changes through re-execution, and carry validated changes forward for developer approval. \AppRef{D} describes the full AgMentor improvement pipeline and its relationship to the comparison-analytics method.

\subsection{How Comparison Analytics Works}

\begin{figure}[ht!]
    \centering
    \includegraphics[width=\linewidth]{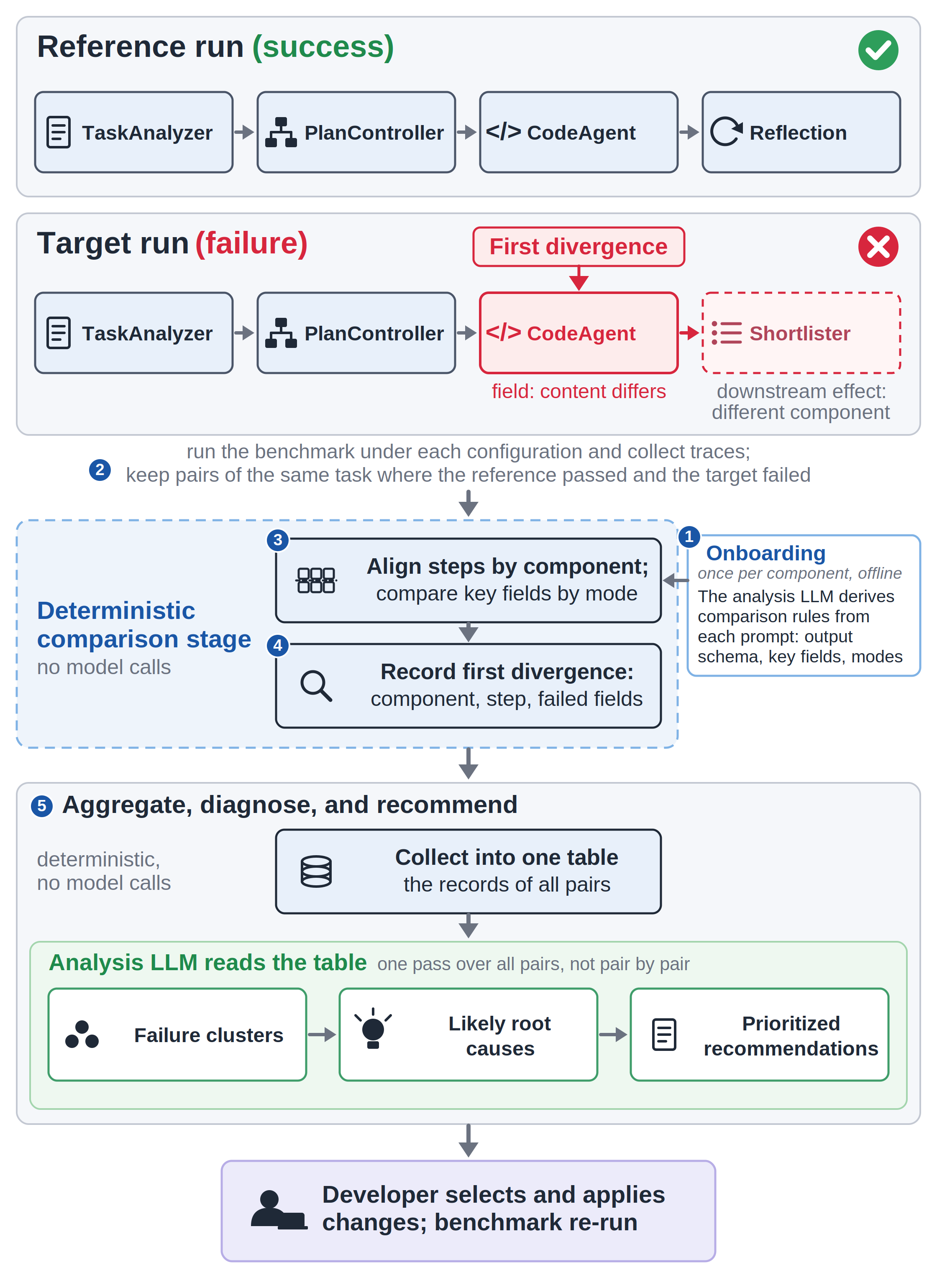}
\caption{Comparison analytics and its inputs. Comparison rules are
synthesized once per component at onboarding (1), and traces are collected
by running the benchmark under each configuration (2). Each successful--failed
pair is then aligned and compared deterministically (3), its first divergence
is recorded (4), and the records are aggregated across pairs for an analysis
LLM to turn into failure clusters, root causes, and prioritized
recommendations (5). Markers 3--5 are Stages 1--3 of the text.}
    \label{fig:pipeline}
\end{figure}

Comparison analytics consumes two inputs prepared earlier in the AgMentor
cycle and transforms them through three stages into developer-reviewable
recommendations. Figure~\ref{fig:pipeline} summarizes the full process;
the stages are described below.

\paragraph{Input 1: comparison rules, synthesized at onboarding.}

A component's output format is usually implicit in its prompt rather than
declared anywhere. Once per component, offline, the analysis LLM reads the
prompt, together with source code, documentation and sample logs where they are
available, and produces two things: an output schema, and a short list of
\emph{key fields}, meaning the fields on which a difference between two outputs
implies a difference in behavior. Each key field is paired with a
\emph{comparison mode}, a deterministic test that returns whether two values at
that field should count as the same. Modes range from exact match to embedding
similarity above a threshold. The same pass configures instrumentation, so that
each prompt execution is captured with the attributes its comparison rules will
need. Where the prompt and the source code disagree, the discrepancy is reported
to the developer and the prompt takes precedence, so a component can be
onboarded even when its code is unavailable. \AppRef{C} gives the
full mode list and the handling of outputs that are not valid JSON.

\paragraph{Input 2: trace pairs, collected from benchmark runs.}

The benchmark is executed under each configuration, repeatedly where run-to-run
variability matters and always so for self-comparison. Each step records the
component invoked, its input and output, and its position in the run. For each
task we then keep the outcome-discordant pairs, meaning those in which the
reference run succeeded and the target run failed, since only those pairs
contain a demonstration and a failure to compare against it. The number of such
pairs grows with the product of the run counts, so a configurable budget selects
a subset, from one representative pair per task up to exhaustive pairing.

\paragraph{Stage 1. Alignment and step comparison.}

Within a pair, steps are matched by component identity, call index, and
parent-span relations where the trace provides them. Matching tolerates gaps, so
one retried or inserted step does not misalign everything after it, and a
position where the two runs invoke different components is recorded as a
\emph{structural divergence}. For each aligned position $i$, both outputs are
parsed against the component's schema and every key field is tested under its
mode:
\begin{equation}
\mathrm{sim}(i)=\!\!\!\bigwedge_{(f,m)\,\in\,F_{c(i)}}\!\!\!
\delta_m\bigl(f(o^{\mathrm{ref}}_i),\,f(o^{\mathrm{tgt}}_i)\bigr),
\label{eq:sim}
\end{equation}
where $F_{c(i)}$ is the key-field list of the component invoked at position $i$,
$f(o)$ is the value that field takes in output $o$, and $\delta_m\in\{0,1\}$ is
the test for mode $m$. A step counts as similar only if every key field passes.
Otherwise it is different, and the fields that failed are retained as evidence.

\paragraph{Stage 2. First divergence.}

The aligned sequence is scanned forward for the earliest step at which
$\mathrm{sim}(i)=0$. We call this the \emph{first divergence}, and it is the one
step the pair is reduced to. It identifies the earliest material behavioral
difference between the executions, providing a candidate locus for diagnosis
before downstream differences accumulate. The record keeps the component, the
step, the fields that failed with the modes that rejected them, and the two
outputs themselves. Comparison continues past the first divergence to
characterize the resulting cascade, stopping where the runs can no longer be
aligned.

\paragraph{Stage 3. Aggregation and recommendations.}
The per-pair records are collected into one table whose rows hold the task, the
outcome, the first-divergence component and step, and the fields that failed.
This table is small enough to fit in a context window that the underlying traces
would exhaust, which is what makes the final step affordable. The analysis LLM
reads the whole table at once, rather than one pair at a time, and returns
clusters of divergences that share a signature, the root cause behind each
cluster stated separately from its symptoms, and a prioritized list of changes.
Reasoning over the aggregate is what makes the output actionable: a
recommendation is grounded in a pattern seen across many traces and is linked
back to the traces that exhibit it, instead of describing one run. The developer
selects which recommendations to apply, applies them, and re-runs the benchmark.

\section{Evaluation}


\subsection{Experimental Setup}
\label{sec:setup}

We evaluate trace comparison for two settings: backbone migration and
self-comparison of repeated runs under the same configuration. For backbone migration, we run CUGA on 128 AppWorld~\cite{trivedi2024appworld} CUGA regression test tasks (43 Easy, 40 Medium, 45 Hard), using Claude Opus~4.5 as the reference model and GPT-OSS-120B as the target. AppWorld exercises multi-step API use, planning, tool selection, and code generation. We also apply the procedure to a ReAct agent, using GPT-5.4 as the reference and GPT-OSS-120B as the target. Recommendations are derived from Test-Easy, the 43 difficulty-level-1 tasks, which are drawn from both Test-Normal and Test-Challenge; the resulting agent is then evaluated on the full Test-Normal and Test-Challenge sets, of which the 43 diagnosis tasks form under 8\%. For self-comparison, we evaluate a LangGraph ReAct agent on GAIA~\cite{mialon2024gaia} Levels~1 and~3 and MiroFlow, a multi-agent deep-research system, on Level~1. Both use Claude Sonnet~4.6, with 10 runs per task. Claude Opus~4.6 is used as the analysis model for CUGA, ReAct AppWorld and GAIA.

All experiments follow the same loop: run the benchmark, analyze successful and failed traces, apply the resulting recommendations, and rerun the same tasks. On AppWorld, Claude Code (effort: Max) first produces an implementation plan from the report (\AppRef{E}) and then applies it; the model configuration remains fixed. We evaluate both reports generated separately for each difficulty split and one report over the full AppWorld run. Only tasks with both successful and failed runs enter GAIA self-comparison.

For AppWorld, we report task success rate and use McNemar's exact test on paired before--after outcomes. For GAIA, accuracy is the mean success rate across the 10 runs, while consistency measures how consistently an agent succeeds across repeated executions of its tasks. If $k$ is the number of executions, the consistency score is the ratio $\mathrm{pass}^k / \mathrm{mean}@k$, where $\mathrm{pass}^k$~\cite{yao2025taubench} is the fraction of tasks that succeeded on all $k$ runs and $\mathrm{mean}@k$ is the fraction of all executions that succeeded. For CUGA and GAIA, the post-fix evaluation reruns tasks used for diagnosis and therefore measures the effectiveness of the diagnose--fix--verify workflow. 
The ReAct AppWorld experiment additionally evaluates the resulting changes on Test-Normal and Test-Challenge tasks.

\subsection{Results}
\label{sec:results}

We examine backbone-migration recovery, generalization to extended task sets, and
reduction of run-to-run instability.

\begin{table}[ht!]
\centering
\small
\setlength{\tabcolsep}{4pt}
\begin{tabular}{@{}lccccc@{}}
\toprule
Split & Tasks & Reference & Before & After & Gain (pp) \\
\midrule
\multicolumn{6}{@{}l}{\textit{CUGA}} \\
\hspace{1em}Easy    & 43  & 93.0 & 62.8 & 72.1 & +9.3 \\
\hspace{1em}Medium  & 40  & 47.5 & 27.5 & 45.0 & +17.5 \\
\hspace{1em}Hard    & 45  & 40.0 & 17.8 & 20.0 & +2.2 \\
\hspace{1em}Overall & 128 & 60.2 & 35.9 & 45.3 & +9.4 \\
\cmidrule(lr){1-6}
\hspace{1em}Overall (single)  & 128 & 60.2 & 35.9 & 46.1 & +10.2 \\
\midrule
\multicolumn{6}{@{}l}{\textit{ReAct}} \\
\hspace{1em}Easy           & 43  & 93.5 & 65.1 & 72.1 & +7.0 \\
\hspace{1em}Test Normal    & 168 & 92.9 & 45.0 & 55.4 & +10.4 \\
\hspace{1em}Test Challenge & 417 & 89.9 & 26.0 & 34.0 & +8.0 \\
\bottomrule
\end{tabular}
\caption{AppWorld success rates before and after trace-guided improvement. For CUGA, Reference uses Opus~4.5; for ReAct, Reference uses GPT-5.4. Before and After use GPT-OSS-120B for both agents. The last CUGA row uses one report over all 128 tasks instead of per-split reports.}
\label{tab:appworld-distill}
\end{table}

\paragraph{Backbone migration.}
Replacing Opus~4.5 with GPT-OSS-120B reduces CUGA's AppWorld success rate from 60.2\% to 35.9\%, a 24.3-point drop. After one round of trace-guided changes, GPT-OSS-120B reaches 45.3\% (+9.4 pp), recovering 39\% of the lost performance. Seventeen tasks switch from failure to success while five regress; the overall improvement is significant under McNemar's exact test ($p=0.017$).

The gains vary substantially by difficulty. Medium improves from 27.5\% to
45.0\% (+17.5 pp), leaving only a 2.5-point gap to Opus~4.5; this improvement
is also significant ($p=0.016$). Easy improves by 9.3 points, from 62.8\% to
72.1\%. Hard improves by only 2.2 points, from 17.8\% to 20.0\%. The breakdown identifies an important empirical boundary: trace-guided changes
nearly close the migration gap on Medium tasks but recover little on Hard
tasks. This pattern is consistent with the approach being most effective when
the target backbone can perform the required behavior but does so unreliably,
rather than when the remaining gap primarily reflects model capability.

We next ask whether the reports need to be generated separately by difficulty. A single report over all 128 tasks reaches 46.1\% (+10.2 pp), compared with 45.3\% (+9.4 pp) for the split-by-split procedure. The difference is one task. In this experiment, therefore, splitting the analysis provides no measurable advantage over a single report, making the latter the simpler workflow for developers.

The improvement is also not limited to CUGA. On AppWorld Test-Easy, applying the procedure to ReAct increases success from 65.1\% to 72.1\% (+7.0 pp). Without further adaptation, the modified agent also improves on Test-Normal set from 45.0\% to 55.4\% (+10.4 pp) and on Test-Challenge from 26.0\% to 34.0\% (+8.0 pp). This provides evidence that the resulting changes generalize beyond the tasks used to generate the recommendations.

\paragraph{What changed.}
For CUGA, the reports exposed recurring failures at several layers of the
system rather than isolated task-specific mistakes. They identified a
\texttt{find\_tools} isolation rule that was stated in the prompt but not
enforced, a premature-finalization classifier that lacked the task context
needed to judge whether execution was actually complete, and underspecified
guidance about supporting tools and unconfirmed capabilities. The corresponding
changes therefore went beyond prompt editing: the parser now enforces tool
isolation, the classifier receives the task and subtask it is judging, and
turns that describe intended actions without emitting code trigger a directive
retry. The reports also showed that context tolerated by Opus~4.5 could distract
GPT-OSS-120B, so the CodeAgent now receives only shortlisted tool signatures
rather than the full tool documentation. In addition, the Shortlister was made
configurable to include required downstream APIs, and final-answer formatting
was moved to a dedicated node rather than left to the CodeAgent. Together,
these changes illustrate the intended use of comparison analytics: recurring
trace divergences are translated into concrete modifications to prompts,
parsers, routing logic, and workflow structure, which are then re-evaluated
against the benchmark.

\paragraph{Self-comparison.}
Self-comparison addresses a different problem: instability without changing
the backbone, which remains Claude Sonnet~4.6 throughout. For the ReAct agent on GAIA Level~3, accuracy increases from 34.0\% to 39.2\% (+5.2 pp), while consistency rises from 47.0\% to 81.2\% (+34.2 pp). The effect is therefore much larger on run-to-run stability than on mean task success.

\begin{table}[ht!]
\centering
\setlength{\tabcolsep}{3pt}
\begin{tabular}{@{}llcccc@{}}
\toprule
& & \multicolumn{2}{c}{Accuracy} & \multicolumn{2}{c}{Consistency} \\
\cmidrule(lr){3-4}
\cmidrule(lr){5-6}
Agent & Level & Before & After & Before & After \\
\midrule
ReAct    & L1 & 72.0 & --   & 86.0 & --   \\
ReAct    & L3 & 34.0 & 39.2 & 47.0 & 81.2 \\
MiroFlow & L1 & 65.0 & 66.0 & 58.0 & 60.8 \\
\bottomrule
\end{tabular}
\caption{GAIA accuracy and consistency before and after trace-guided changes. Values are percentages. ReAct Level~1 has no post-fix result because no modification was applied.}
\label{tab:gaia}
\end{table}

This result matches the intended role of self-comparison: the analysis starts from tasks for which the same configuration succeeds on some runs and fails on others, making inconsistent behavior itself the diagnostic signal. After the resulting changes, ReAct Level~3 becomes substantially more stable while also improving average accuracy. For deployed agents, this reduction in stochastic failure can be important even when the change in mean accuracy is more modest.

The change behind this gain came from one recurring divergence: comparison analytics associated repeated web-search divergence with a missing source-prioritization and convergence policy, and recommended that the agent extract the answer once the target document had been reached rather than continue searching.

MiroFlow Level~1 shows a smaller effect. Accuracy increases from 65.0\% to 66.0\%, and consistency from 58.0\% to 60.8\%. ReAct Level~1 was not modified, so we report only its baseline performance. The contrast across settings shows that trace-guided changes do not produce uniform gains: the largest effect in these experiments is the reduction in inconsistent behavior for ReAct Level~3.

\section{Pilot Deployment and Engineering Validation}

\subsection{Integration and Engineering Validation}

Comparison analytics is deployed as part of the AgMentor improvement workflow described above; \AppRef{A} shows the developer-facing interface. AgMentor can run comparison analytics on its own, without its other analytics, which is the mode used in the experiments reported in this paper. AgMentor is used by several teams inside IBM, including the CUGA team; CUGA in
turn has several significant users within the company.

Beyond benchmark improvement, we examined whether comparison analytics
identifies problems that CUGA developers had recorded independently. We
cross-referenced 30 CUGA-related findings against the CUGA issue repository.
Repeated findings across experimental configurations reduced these to 19
distinct findings, of which ten matched open issues, three matched issues
already resolved, two were new, and four were judged doubtful. The matches
with open issues covered failure families such as pagination and looping,
incomplete shortlisting, read-before-write grounding, and incorrect completion
behavior. In one particularly direct case, the finding that the agent should
verify the target item set before bulk mutation matched an existing
read-before-write issue and cited the same benchmark tasks that developers had
recorded as evidence. The two new findings, failure to verify ambiguous
entities before selection and failure to enumerate application scope before
operations spanning multiple applications, led to new CUGA issues. Both had
escaped notice even though CUGA developers routinely analyze failure logs with
coding agents such as Claude Code and Codex.

The cross-check also exposed limitations of automated diagnosis and
recommendation. The four doubtful findings proposed mechanisms that did not
match the way CUGA actually executes; for example, some treated the ordering
of shortlisted tools as though it determined their execution order. In
addition, a plausible recommendation reproduced a completion-state mechanism
that CUGA developers had previously evaluated and found to increase execution
cost without improving accuracy. This cross-check is not a formal estimate of
diagnostic accuracy, since the issue repository is incomplete and was not
built as an annotation set. It does show that the analytics detects real
application weaknesses, while the disagreements show why its outputs cannot be
treated as ground truth.

\subsection{Deployment Lessons and Path Forward}

Several lessons emerged from integrating comparison analytics into AgMentor. First, a successful trace is a useful behavioral
reference, but not a gold execution plan. Different successful runs may follow
different valid trajectories, so comparison should focus on material component
behavior rather than exact imitation. Accordingly, comparison rules operate on
component-specific output fields and behavioral properties rather than textual
equality.

Second, the most useful engineering unit is a recurring pattern across trace
pairs, not an isolated divergence. The first divergence indicates where two
executions first differ materially, while later divergences show how the
difference propagates. Neither proves causality by itself. Aggregating evidence
across tasks helps separate recurring component weaknesses from
execution-specific variation and produces issues at a more actionable
granularity.

Third, diagnosis and recommendation have different reliability requirements.
Repeated evidence for a problem does not guarantee that a proposed modification
will fix it. Recommendations may target the wrong mechanism, overfit the
observed traces, or introduce regressions elsewhere, as the CUGA cross-check above
illustrates. AgMentor therefore treats recommendations as hypotheses and
validates them through re-execution, including regression checks outside the
targeted failure cluster.

Two limitations also became clear. First, comparison analytics cannot compensate for capabilities the backbone lacks: our largest gains came where the target backbone could solve a task but did so inconsistently, so backbone migration is a system-adaptation problem, but system adaptation is not a substitute for model capability.
Second, the method depends on sufficiently complete and correctly attributed
telemetry. Component identities, outputs, and comparison fields must be
recoverable from the application and its traces. AgMentor reduces this burden by
discovering prompts and schemas and generating comparison rules
automatically, but those rules must be regenerated and checked as the
application evolves.

The next deployment stage is broader validation across additional agent
architectures, development teams, and evaluation environments, together with
continuous evaluation of model and configuration changes. Wider deployment
should track developer-confirmed findings, unsupported diagnoses,
recommendations that survive regression testing, and the cost of onboarding
and analysis. Overall, our results show that comparison analytics can turn
existing execution traces into actionable, developer-validated improvements
for agentic systems.



\bibliography{bib}

\ifwithappendix

\appendix
\setcounter{secnumdepth}{1}

\section*{Appendix}

\section{Developer Interface}
\label{app:ui}

\begin{figure*}[ht!]
\centering
\includegraphics[width=\linewidth]{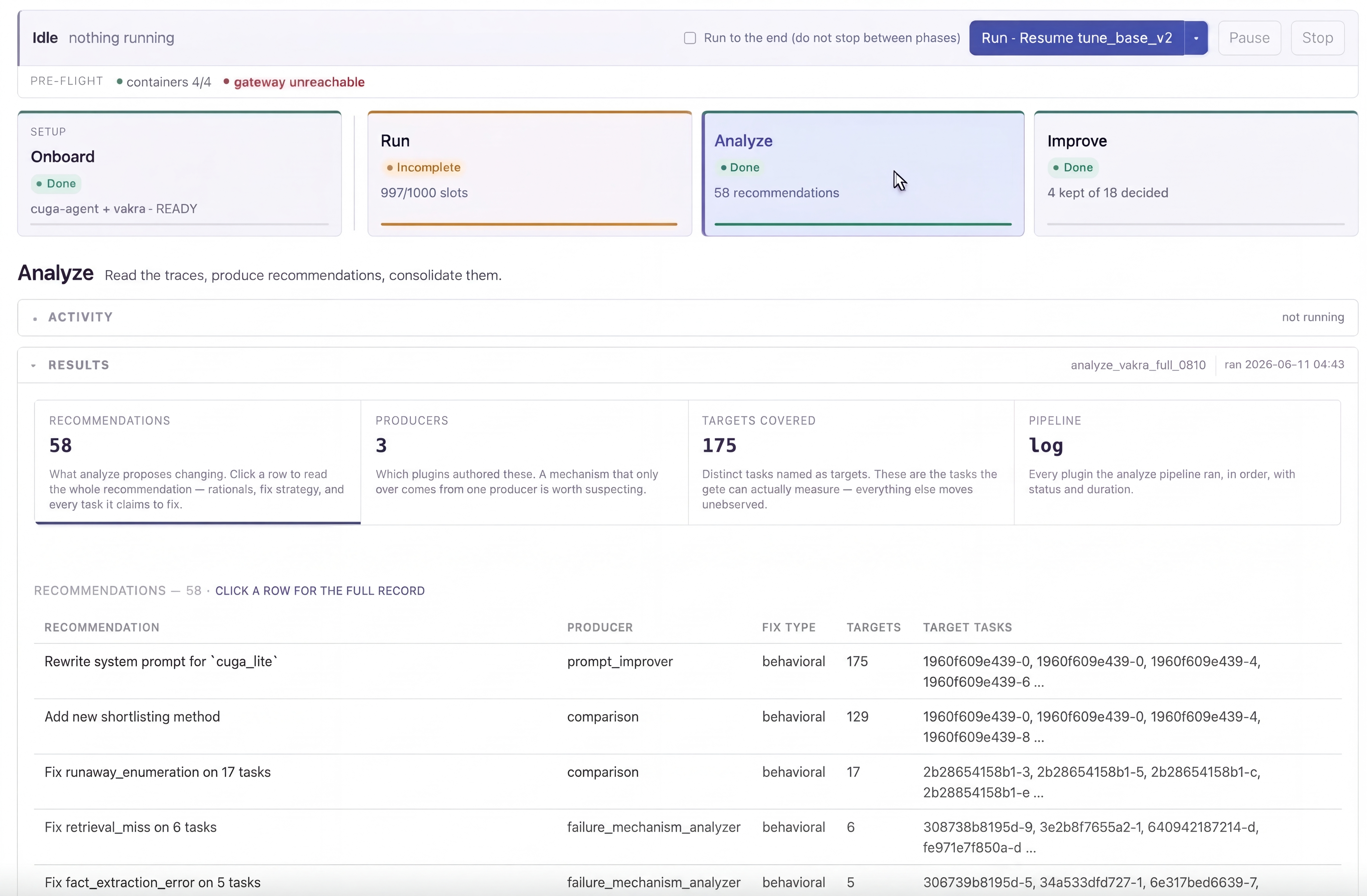}
\caption{AgMentor developer interface at the Analyze stage. The stage
strip tracks Onboard, Run, Analyze, and Improve for the onboarded
application. The results panel summarizes one analysis run, and each
recommendation row names its producer, fix type, and target tasks, opening
to the full record with rationale and fix strategy.}
\label{fig:ui}
\end{figure*}

Figure~\ref{fig:ui} shows AgMentor as an agent developer sees it at the
Analyze stage. The strip across the top tracks the four stages of the
improvement cycle for the onboarded application: \emph{Onboard}, which
discovers components and generates the comparison rules;
\emph{Run}, which executes the benchmark and reports how many evaluation
slots completed; \emph{Analyze}, which reads the traces and produces
recommendations; and \emph{Improve}, which records the developer's
decisions on them. A pre-flight line above the strip reports the health of
the execution containers and the model gateway, so that infrastructure
problems can be told apart from agent failures before a pipeline is resumed.

The results panel summarizes one analysis run: the number of
recommendations, the number of \emph{producers}, meaning the analytics
plugins that authored them, the number of distinct benchmark tasks named as
targets, and a log of every plugin that ran with its status and duration.
Comparison analytics is one producer alongside others, such as a prompt
improver and a failure-mechanism analyzer, and plugins that failed or were
skipped are listed explicitly rather than silently omitted. Each row of the
recommendation table gives the recommendation, its producer, the fix type,
the number of tasks it claims to fix, and the identifiers of those tasks,
which link back to the evidence traces; opening a row shows the full record
with rationale and fix strategy. The target count supports targeted validation of the recommendation, while broader benchmark re-execution can be used to detect regressions outside the targeted tasks. The
developer keeps or discards each recommendation, and the Improve stage
carries the kept ones forward for application and re-evaluation.

\section{Related Work in Full}

\label{app:related}


\paragraph{Observability and evaluation.}
The OpenTelemetry GenAI semantic conventions and the platforms built on them
capture model calls, tool use, intermediate decisions, errors and system state
in a standard form~\cite{openllmetry2025,langfuse2026}, and recent work extends
this into an operations pipeline for agentic
systems~\cite{moshkovich2025agentops}. A parallel line makes outcomes
measurable, through task-success metrics and agent benchmarks
\cite{yehudai-2026-survey} and through LLM judges that read a trajectory and
classify it. Together these tell a developer that a run failed and let them
inspect what happened, but neither says which component to change. Judges do not
close that gap on their own. They are costly on long traces and sensitive to
context length, prompt wording and non-determinism, and prior work shows that
they misclassify trajectories and behave inconsistently across
benchmarks~\cite{lu2025agentrewardbench}.

\paragraph{Failure attribution.}
Attribution takes a failed trajectory and names the responsible component and
the decisive step. The Who\&When benchmark shows how hard this is, reporting
$53.5\%$ accuracy at naming the responsible agent and $14.2\%$ at naming the
step~\cite{zhang2025whowhen}. TRAIL reports similarly low accuracy for localizing errors in GAIA and SWE-bench traces~\cite{deshpande2025trail}, and the MAST taxonomy attributes many multi-agent failures to system design and coordination rather than to model capability alone \cite{cemri2025mast}. Stronger results come from counterfactual replay,
which re-executes a perturbed step and observes whether the outcome
flips~\cite{zhang2025agentracer,bonagiri2026causalflow}. Replay establishes
causality soundly, but it needs a replayable environment and repeated
executions, which are unavailable when the evidence is telemetry already
collected from evaluation or production runs. It also returns a verdict about
one trajectory rather than a change a developer can make.

\paragraph{Automated repair and adaptation.}
A third line changes the system instead of explaining it. Automated repair and
harness adaptation search over prompts, tool sets and orchestration and keep the
variants that score better, recovering a large fraction of frontier performance
on smaller backbones~\cite{chen2026harnessfix,yang2026harness,khattab2024dspy,yuksekgonul2025textgrad,hu2025adas}. These methods
assume a search budget and an executable benchmark, and they optimize without
explaining, so the developer sees a better score without seeing which behavior
changed. In enterprise settings that is often the blocking issue, because a
change to a deployed agent has to be understood and approved before it ships.

\paragraph{Contrastive analysis.}
One result from the repair line points back at attribution: presenting a judge
with a matched pair of successful and failed trajectories for the same task
yields better failure analysis than inspecting the failure
alone~\cite{mulian2026agentfixer}. ExpeL similarly distills reusable insights by contrasting successful and failed trajectories \cite{zhao2024expel}. That is the result this paper builds on. What
it leaves open is that the comparison itself is handed to the judge, so it
inherits the cost, context-length and reproducibility limits above, and the full
analysis is repeated for every pair. Comparison analytics keeps the contrastive
framing and makes the comparison deterministic, so only the interpretation of
the pooled result requires a model call.

\section{Comparison Specification Details}
\label{app:spec}
This appendix provides additional specification details for comparison
analytics, including comparison modes, output normalization, pair selection,
and alignment.

\paragraph{Key fields and comparison modes.}
The specification produced for a component consists of its inferred output
schema and a list of key fields. Each key field is a path into the schema,
resolving either to a single value or element-wise across a list of objects, and
carries one comparison mode. A mode is a deterministic predicate on two values
returning $1$ when they count as the same and $0$ otherwise. The available modes
are exact match, fuzzy string match, semantic similarity by embedding cosine
above a threshold, approximate numeric equality, and field presence. Related similarity measures have been explored for dialog comparison~\cite{lavi2021we}.


The list is chosen to be as short as possible while retaining every field on
which a difference implies a behavioral difference. Fields that vary freely
without changing what the system does, such as an explanatory preamble, are
excluded, which is what prevents cosmetic wording differences from registering
as divergences.

\paragraph{Outputs that are not valid JSON.}
Where a component emits text that does not parse against its schema, onboarding
also synthesizes a normalizer, a deterministic function that projects the raw
output onto the schema. Normalizers are generated once alongside the
specification and run inside the deterministic comparison stage.

\paragraph{Pair-selection budget.}
For a task $t$, let $R^{\mathrm{ref}}_t$ and $R^{\mathrm{tgt}}_t$ be the run sets
under the two configurations. The candidate pool is every cross pair in which
the reference run succeeded and the target run failed, so its size grows with
$|R^{\mathrm{ref}}_t|\cdot|R^{\mathrm{tgt}}_t|$ summed over tasks. Three
selection policies are supported: one representative pair per task, a sampled
quota per task, and exhaustive pairing, each bounded by a global cap. Exhaustive
pairing surfaces more divergences at higher cost, and sampled policies keep a
run cheap. Where the cap admits fewer tasks than are available, tasks are chosen to
be maximally dissimilar in their formulations, so a restricted budget still
spans heterogeneous task types.

\paragraph{Alignment.}
Steps are matched by component identity, call index, and parent-span relations
where the instrumentation records them. Matching admits gaps in either sequence,
so a retried or inserted step does not shift every subsequent position. A
position at which the two runs invoke different components is recorded as a
structural divergence, and comparison of the pair terminates at the first point
where alignment can no longer be established, which is typically a structural
divergence.

\section{AgMentor Improvement Pipeline}\label{app:AgMentor}

This appendix maps the two inputs and three stages of comparison analytics
(Approach section) onto the AgMentor improvement pipeline: Input~1 spans
Discovery, Definition of Custom Analytics, and Instrumentation; Input~2
spans Testing and Measurement; Stages~1--2 are realized in Issue Detection;
and Stage~3 in Diagnosis and Recommendation Generation.

The improvement cycle begins with \textit{Discovery} of the application's
intended behavioral model, followed by the \textit{Definition of Custom
Analytics and KPIs}. The application is then \textit{Instrumented}, after which
benchmark suites and evaluation methods are onboarded to enable repeated
\textit{Testing}. The resulting telemetry drives \textit{Measurement} of
observed behavior and its comparison against the intended model, enabling
\textit{Issue Detection}, then \textit{Diagnosis and Root Cause Analysis},
\textit{Recommendation Generation}, \textit{Optimization}, and finally
\textit{Fix Application and Re-testing}. This paper concerns the development
phase, where the application and evaluation assets are under direct developer
control, though the telemetry analyzed may originate in production and the
resulting changes be applied in a subsequent release.

\paragraph{Discovery.}
AgMentor analyzes code and configuration to discover components, workflows, tools,
prompts and their relationships, building a persistent behavioral model reused
throughout the pipeline. For comparison analytics it identifies every prompt in
the codebase, including system prompts, task prompts, tool descriptions and
templates, and assigns each a persistent component identity, which is what lets
later stages attribute telemetry back to the component that produced it. In the
same pass it recovers each component's output schema from source code,
corroborating the schema inferred from the prompt during onboarding, and reports
discrepancies to the developer.

\paragraph{Definition of Custom Analytics and KPIs.}
Enterprise applications need domain-specific metrics beyond the built-in ones,
so AgMentor exposes an Analytics SDK for defining custom analytics, KPIs and their
processing logic, together with agentic skills that help configure them during
onboarding. Comparison analytics is one such custom analytics. A dedicated
configuration skill reads the prompt inventory and output schemas from Discovery
and generates the comparison rules, fixing
which attributes are extracted from telemetry for each prompt and the mode
assigned to each. The configuration is regenerated on demand, so the analytics
needs no manual customization and remains robust to prompt and schema drift.

\paragraph{Instrumentation.}
A built-in skill captures prompts, responses, execution context, workflow
structure, metadata and evaluation results in the standardized representation.
For comparison analytics the generated configuration matches each prompt
execution to its extraction and comparison rules, so the information needed
downstream is captured consistently across every execution.

\paragraph{Testing.}
Benchmark suites are executed repeatedly against functional and non-functional
requirements, including accuracy, consistency, latency, cost, robustness and
policy conformance, while accounting for non-determinism. Comparison analytics
draws on accuracy and consistency. For backbone migration the suite runs under
each configuration. For self-comparison, repeated execution under one
configuration yields both successful and unsuccessful runs of the same task.

\paragraph{Measurement.}
Raw traces become quantitative assessments, with built-in and custom analytics
applied to every execution and KPIs aggregated across repeated runs. For
comparison analytics this computes per-task accuracy and consistency, which then
gate the analysis. In backbone migration, tasks are eligible for comparison when at least one reference execution succeeds and at least one target execution fails. In self-comparison, tasks are eligible when the same configuration produces both successful and failed executions.

\paragraph{Issue Detection.}
Behaviors associated with degraded performance are identified and prioritized,
emitting structured issues with supporting evidence. For comparison analytics
this realizes pair selection, alignment and first-divergence detection. Each
selected pair is walked step by step and the resulting divergences emitted as
issues for diagnosis.

\paragraph{Diagnosis and Recommendation Generation.}
Diagnosis combines execution telemetry, the behavioral model, evaluation results
and issue information to explain the patterns responsible for degraded
performance. The distinguishing property of comparison analytics here is that it
reasons over all issues together rather than pair by pair. Recommendation
Generation turns the diagnosed causes into changes that preserve intended
functionality, produced within the same diagnosis and recommendation stage, so each cluster arrives with the concrete prompt-level and behavioral changes expected to eliminate its
cause.

\paragraph{Optimization and Validation.}
Because a complex system is analyzed by several complementary analytics,
Optimization weighs recommendations from all of them against business
objectives, balancing accuracy, consistency, latency, cost and implementation
effort. Validation re-executes the benchmark suite on the modified system and
evaluates it through the same measurement pipeline, so the resulting telemetry
confirms that the intended metrics improved without regressions.

\paragraph{Partial pipelines.}
AgMentor can execute complete or partial improvement pipelines, so an individual
analytics can be evaluated on its own or in combination with others. This is
what allows the contribution of comparison analytics to be assessed in isolation
while preserving its integration in the broader workflow, and it is the mode
used for the experiments in this paper.

\section{Process Prompts}
\label{app:prompts}

This section collects the artifacts defining each stage of our improvement
loop. Pairs of traces for the same task, one successful and one failed, are
aligned and compared field by field, yielding a trace-comparison report
(Figure~\ref{fig:trace-comparison}) that records the \emph{first divergence}:
the earliest disagreeing step, its agent, and the offending fields. The first
divergence is the primary signal; later differences are kept as evidence of
how it propagates.
First divergences are then aggregated across tasks into failure clusters
(Figure~\ref{fig:cluster-record}), each with an affected agent, examples,
severity, and recommended actions, and consolidated into a comparison report
(Figure~\ref{fig:comparison-report}) organized as clusters, root causes, and
remediation actions with explicit cross-references between them. That report is
handed to an implementing coding agent using the prompt in
Figure~\ref{app:codingprompt}, which grants full repository access and requires
the agent to map each finding to concrete files and functions while explicitly
forbidding code changes at this stage, keeping diagnosis separate from repair.
Figure~\ref{fig:impl-plan} shows an excerpt of the resulting plan.

\begin{figure*}[p]
\caption{Example Trace-Comparison Report Format.}
\label{fig:trace-comparison}
\begin{verbatim}
Task: <task description>

Successful trace: <trace id>
Failed trace: <trace id>

Step 1:
  Successful agent: TaskAnalyzer
  Failed agent: TaskAnalyzer
  Field: relevant_apps
  Successful value: [...]
  Failed value: [...]
  Comparison mode: exact_match
  Result: different

First divergence:
  Agent: TaskAnalyzer
  Step: 1
  Failed fields: relevant_apps
  Interpretation: incorrect or misspelled app selection
\end{verbatim}
\end{figure*}

\begin{figure*}[t]
\caption{Example Failure-Cluster Record.}
\label{fig:cluster-record}
\begin{verbatim}
{
  "cluster_name": "Shortlister -- Tool misselection and ranking errors",
  "affected_agent": "Shortlister",
  "description": "Shortlister selected tools that were related to the task
                  but insufficient for completing the full workflow.",
  "representative_examples": [
    "Wishlist task where product search was selected instead of wishlist retrieval",
    "Spotify task where playlist listing was selected but update endpoint was omitted"
  ],
  "severity": "high",
  "recommended_actions": [
    "Add workflow-aware intent-to-tool mapping",
    "Require Shortlister to include downstream APIs needed for task completion",
    "Add reranking based on required fields and workflow prerequisites"
  ]
}
\end{verbatim}
\end{figure*}

\begin{figure*}[t]
\caption{Prompt Given to the Implementing Coding Agent.}
\label{app:codingprompt}
\begin{verbatim}
You are tasked with analyzing a trace analysis report from an <benchmark_name>
benchmark run and producing a detailed improvement plan for the CUGA agent 
codebase. Do NOT make any code changes yet — only produce a plan.

## Inputs
1. **Trace analysis report:** "Path/to/report"
2. **Trace comparison report:** "Path/to/report"
3. **Prompt used To Compare By:** "Path/to/prompt"
4. **CUGA agent repo:** you have full access to the codebase at "Path/to/repo"

## Your Task

### Step 1 — Understand the codebase
Explore the CUGA agent repo thoroughly. Read the main entry points, agent loop, 
tool definitions, prompt templates, and any config files. Build a clear mental 
model of how the agent currently works.

### Step 2 — Read the report
Read the trace analysis report in full. Identify every finding, failure 
pattern, bottleneck, and recommendation it contains.

### Step 3 — Cross-reference findings with the code
For each finding in the report, locate the exact file(s), function(s), or 
prompt(s) in the codebase that are responsible. Be specific — include file 
paths and line numbers where possible.

### Step 4 — Produce an improvement plan
Write a structured improvement plan as a markdown document saved to 
`improvement_plan.md` at the root of the repo. The plan must include:

**Executive Summary**
A short paragraph summarizing the most impactful changes and the expected 
overall improvement.

**Findings → Root Cause Mapping**
A table or list mapping each report finding to its root cause in the code.

**Proposed Changes**
For each proposed change:
- Title and priority (Critical / High / Medium / Low)
- Which finding(s) it addresses
- Exact files and functions that would be modified
- A clear description of what would change and why
- Any risks or tradeoffs to be aware of

**Recommended Implementation Order**
A sequenced list of changes in the order they should be implemented, with a 
brief rationale for the ordering (e.g. dependencies between changes, highest 
ROI first).

**Out of Scope**
Anything the report mentions that you are deliberately not addressing, and why.

## Constraints
- No constraints on scope — you have full freedom to propose any changes you 
believe will improve the agent.
- Do NOT implement any changes. The output of this task is the plan only.
- Be specific and actionable. Vague suggestions like "improve prompting" are 
not acceptable — every item must reference concrete code locations.
- Can't change configuration
\end{verbatim}
\end{figure*}

\begin{figure*}[t]
\caption{Example Comparison Report on AppWorld.}
\label{fig:comparison-report}
\begin{verbatim}
    # Failure Clusters

## Premature Shortlister invocation after CodeAgent tool discovery
**Severity:** high

In the majority of failed traces, after the CodeAgent performs tool discovery 
(calling `find_tools`), the next step routes to the Shortlister agent instead 
of the Reflection agent. In successful traces, the CodeAgent's tool discovery 
output is first evaluated by the Reflection agent before proceeding. This 
pattern appears in 12+ comparisons (1, 2, 3, 4, 5, 8, 11, 12, 15, 18, 19, 20) 
and represents the most common failure mode.

**Examples:**
- Comparison 1: CodeAgent discovers Gmail tools → Failed goes to Shortlister,
Successful goes to Reflection
- Comparison 4: CodeAgent discovers Spotify tools → Failed goes to Shortlister,
Successful goes to Reflection
- Comparison 11: CodeAgent discovers Amazon tools → Failed goes to Shortlister, 
Successful goes to Reflection
- Comparison 19: CodeAgent discovers Supervisor tools → Failed goes to 
Shortlister, Successful goes to Reflection

---

## CodeAgent content verbosity difference causing routing divergence
**Severity:** high

The failed model's CodeAgent frequently produces different content at the 
initial tool discovery step. In some cases it outputs explanatory text ("I need
to discover...") while the successful model outputs empty or minimal content. 
In other cases the pattern is reversed. This content difference, while 
seemingly minor, correlates with downstream agent routing failures (Reflection 
vs Shortlister).

**Examples:**
- Comparison 1: Successful trace has empty content, Failed trace has "I need to
discover Gmail tools..."
- Comparison 4: Successful trace has empty content, Failed trace has "I need to 
discover Spotify tools..."
- Comparison 19: Successful trace has empty content, Failed trace has "We need 
to discover the Supervisor API tools..."
- Comparison 10: Successful trace has descriptive content, Failed trace has 
empty content

---

## Incorrect application identification in TaskAnalyzer
**Severity:** medium

In some tasks, the failed model's TaskAnalyzer identifies incorrect or missing 
relevant applications, leading to cascading failures in decomposition and 
execution. This causes wrong task decomposition structures and incorrect agent 
routing downstream.

**Examples:**
- Comparison 7: Failed trace identifies only ['venmo'] instead of ['venmo', 
'phone'], missing the phone app needed for contact resolution
- Comparison 9: Failed trace identifies ['amazon', 'supervisor'] instead of 
just ['amazon'], adding an unnecessary supervisor dependency
- Comparison 14: Failed trace identifies ['file_system', 'gmail'] instead of 
['gmail', 'file_system', 'phone'], missing the phone app needed to resolve 
manager's email

---

## PlanController subtask specificity divergence
**Severity:** medium

In several multi-app tasks, the PlanController's `next_subtask` field shows 
semantic differences between successful and failed traces. The failed model 
tends to produce less specific or differently structured subtask descriptions, 
which subsequently affects CodeAgent behavior.

**Examples:**
- Comparison 6: Successful trace specifies "Call the Amazon API to 
retrieve...payment method identifier", Failed specifies "Retrieve the payment 
details...card identifier or last 4 digits"
- Comparison 13: Successful trace mentions "Use the Phone API to retrieve 
Chelsea's contact information (Venmo handle or phone number)", Failed says 
"Retrieve Chelsea's contact information to help identify them"
- Comparison 22: Successful trace provides detailed normalization instructions,
Failed simply says "Retrieve the contact information"

---

## Reflection agent replaced by Shortlister in CodeAgent's second invocation
**Severity:** medium

In Comparison 5, 15, 16, and 23, the divergence occurs at a later stage where 
after a successful tool discovery and initial Reflection, the failed model 
routes to Shortlister (or another unexpected agent) instead of continuing the 
expected Reflection → CodeAgent execution cycle.

**Examples:**
- Comparison 5: Step 5 routes to Reflection (successful) vs Shortlister 
(failed) after initial tool discovery
- Comparison 15: Step 4 routes to Shortlister (successful) vs Reflection 
(failed) — inverted pattern
- Comparison 23: Step 6 routes to Reflection (successful) vs Shortlister 
(failed)

---

## CodeAgent premature task completion
**Severity:** medium

The failed model's CodeAgent sometimes presents results prematurely or provides 
verbose final-answer-like outputs before the task is actually complete, 
preventing proper handoff to subsequent agents or subtasks.

**Examples:**
- Comparison 10: Failed CodeAgent outputs empty content at step 4 while 
successful outputs descriptive intent
- Comparison 16: Failed CodeAgent outputs a full formatted table of 20 
coworkers as a "final answer" instead of storing data for the next subtask
- Comparison 22: Failed CodeAgent presents formatted contact tables instead of 
continuing to the Venmo befriending step

---

# Root Causes

## Inconsistent CodeAgent output format affecting agent routing logic

The CodeAgent's `content` field appears to influence which agent is called next 
(Reflection vs Shortlister). The failed model produces content that doesn't 
match the expected pattern/format that triggers Reflection as the next step. 
When the content is empty in cases where it shouldn't be, or verbose when it 
should be concise, the routing logic misinterprets the execution state and 
routes to the wrong downstream agent.

**Related clusters:** Premature Shortlister invocation after CodeAgent tool discovery, CodeAgent content verbosity difference causing routing divergence

---

## Missing or incorrect relevant_apps identification propagates errors

When the TaskAnalyzer fails to identify the correct set of relevant 
applications, it creates a cascade: wrong decomposition → wrong subtask count → 
wrong agent routing (e.g., Plan Controller skipped for single-app tasks, or 
unnecessary apps added). This is a planning-level error that corrupts the 
entire execution trace.

**Related clusters:** Incorrect application identification in TaskAnalyzer

---

## Agent routing depends on implicit output structure rather than explicit 
signals

The system appears to route between agents (particularly Reflection vs 
Shortlister after CodeAgent) based on implicit characteristics of the 
CodeAgent's output rather than explicit routing signals. This makes the system 
fragile to variations in LLM output style, verbosity, or format.

**Related clusters:** Premature Shortlister invocation after CodeAgent tool 
discovery, CodeAgent content verbosity difference causing routing divergence, 
Reflection agent replaced by Shortlister in CodeAgent's second invocation

---

## PlanController under-specification leads to ambiguous CodeAgent behavior

When the PlanController produces less specific subtask descriptions, the 
CodeAgent receives insufficient guidance, leading to different execution 
approaches (e.g., exploring tools vs. directly acting), which then affects the 
output format and downstream routing.

**Related clusters:** PlanController subtask specificity divergence, CodeAgent 
premature task completion

---

## Failed model tendency toward premature completion signals

The failed model has a tendency to treat intermediate results as final outputs, 
presenting formatted data (tables, summaries) instead of storing variables for 
subsequent processing. This behavior signals task completion to the routing 
system prematurely, preventing the workflow from advancing to remaining 
subtasks.

**Related clusters:** CodeAgent premature task completion, Reflection agent replaced by Shortlister in CodeAgent's second invocation

---

# Remediation Actions

## Add explicit routing signals in CodeAgent output schema
**Severity:** high

Define a structured output field (e.g., `execution_state: "discovery_complete" 
| "code_executed" | "task_complete"`) in the CodeAgent's output that explicitly 
signals whether Reflection or Shortlister should be called next. This removes 
dependence on implicit content parsing for routing decisions.

**Related clusters:** Premature Shortlister invocation after CodeAgent tool 
discovery, CodeAgent content verbosity difference causing routing divergence, 
Reflection agent replaced by Shortlister in CodeAgent's second invocation

---

## Enforce Reflection-after-CodeAgent rule in workflow controller
**Severity:** high

Add a hard architectural constraint that after any CodeAgent execution 
(especially tool discovery calls), the Reflection agent must always be invoked 
before any other agent (including Shortlister). The Reflection agent should 
then decide whether Shortlister is needed. This prevents the most common 
failure pattern observed in 12+ tasks.

**Related clusters:** Premature Shortlister invocation after CodeAgent tool 
discovery, Reflection agent replaced by Shortlister in CodeAgent's second 
invocation

---

## Improve TaskAnalyzer prompt with explicit app-selection heuristics
**Severity:** high

Revise the TaskAnalyzer system prompt to include rules like: "If the task 
requires identifying a person by name/relationship and then interacting with 
them on another platform, include 'phone' as a relevant app for contact 
resolution." Add few-shot examples covering common patterns (contact 
resolution, payment requests, email to specific relationships).

**Related clusters:** Incorrect application identification in TaskAnalyzer

---

## Standardize CodeAgent content format for tool discovery steps
**Severity:** medium

Add explicit instructions in the CodeAgent's system prompt requiring a specific
format for tool discovery outputs (e.g., must include a brief statement of
intent followed by the tool call, or must be empty/null if only a tool call is 
being made). This reduces ambiguity in routing decisions.

**Related clusters:** CodeAgent content verbosity difference causing routing
divergence, Premature Shortlister invocation after CodeAgent tool discovery

---

## Add PlanController output validation for subtask specificity
**Severity:** medium

Implement a validator that checks PlanController's `next_subtask` field for
minimum specificity requirements (e.g., must reference specific API parameters,
must include variable names for stored results, must specify filtering criteria
when applicable). Reject vague subtasks and prompt regeneration.


**Related clusters:** PlanController subtask specificity divergence, CodeAgent premature task completion

---

## Add anti-premature-completion guardrails in CodeAgent
**Severity:** medium

Modify the CodeAgent's system prompt to explicitly prohibit presenting formatted final results (tables, summaries) during intermediate steps. Include
a rule: "If there are remaining subtasks, store results in variables and output
a brief status message rather than a formatted presentation."

**Related clusters:** CodeAgent premature task completion

---

## Introduce integration tests for agent routing sequences
**Severity:** medium

Create a test suite that validates the expected agent sequence for common task patterns (single-app tool discovery, multi-app orchestration, iterative code
execution). Tests should assert that Reflection always follows CodeAgent tool
discovery, and that Shortlister only appears after explicit Reflection 
recommendation.

**Related clusters:** Premature Shortlister invocation after CodeAgent tool discovery, Reflection agent replaced by Shortlister in CodeAgent's second
invocation, CodeAgent content verbosity difference causing routing divergence


---
\end{verbatim}
\end{figure*}

\begin{figure*}[t]
\caption{Example Implementation Plan (Partial).}
\label{fig:impl-plan}
\begin{verbatim}
    ## Recommended Implementation Order

1. **Change #1 — `app_matcher` prompt expansion.** Zero code risk, single file,
and it's the root of the highest-severity cascading failure (missing apps →
under-decomposition). Ship first and re-run the benchmark to see how much of
clusters #1/#2/#7 collapse on their own before investing in the heavier
structural validator (#3).
2. **Change #2 — `find_tools` bounded timeout + retry.** Independent of #1,
addresses a separate high-severity cluster (#3) with a self-contained code
change in one helper module. Do this in parallel with #1 since they don't
interact.

3. **Change #4 — Reflection mandatory pagination check.** Independent, prompt-
only, addresses cluster #8 directly. Low risk, do early.

4. **Change #3 — Task Decomposition coverage validator.** Do this *after* #1 
ships and is measured — if #1 alone fixes most missing-app cases, the 
validator's retry path will fire rarely, which is the goal (a safety net, not a 
primary mechanism). Implementing it before measuring #1 makes it harder to 
isolate which change drove the improvement.

5. **Change #5 — Shortlister tie-break rule.** Lower confidence of impact; do 
after the higher-confidence changes land so its effect can be measured in 
isolation.

6. **Change #6 — extra Task Decomposition example.** Cheap, do 
opportunistically alongside #1 (same file family) or defer — non-blocking.

7. **Change #7 — investigate loop/retry stall.** Schedule as a research spike 
once the above changes are in and a fresh trace comparison run is available, 
since some Comparison-34/39-style cases may already disappear as a side effect 
of #1/#3.

Rationale for this ordering: changes 1, 2, and 4 are independent, low-risk, and
each targets a distinct high-severity cluster — they should ship together and 
be measured against a fresh benchmark run before adding the heavier validator 
(#3), so the plan doesn't conflate "app matching got better" with "the 
validator's retry masked a still-broken app matcher."

\end{verbatim}
\end{figure*}

\fi 

\end{document}